\documentclass[12pt,journal,onecolumn]{IEEEtran}
\usepackage{amsmath,amssymb,booktabs}
\usepackage{cite}
\usepackage[hidelinks]{hyperref}
\allowdisplaybreaks[2]
\newcommand{\F}{\mathbb F}
\newcommand{\wt}{\operatorname{wt}}
\newcommand{\Tr}{\operatorname{Tr}}
\newcommand{\rk}{\operatorname{rank}}
\newcommand{\Hull}{\operatorname{Hull}}
\newcommand{\lcd}{d_{\mathrm{LCD}}}
\newcommand{\lcp}{d_{\mathrm{LCP}}}
\newcommand{\lin}{d_{\mathrm{lin}}}
\newcommand{\T}{^{\mathsf T}}
\newcommand{\eps}{\varepsilon}
\newtheorem{thm}{Theorem}
\newtheorem{lem}{Lemma}
\newtheorem{cor}{Corollary}
\newtheorem{prop}{Proposition}
\title{Exact Distance Gaps Between Binary Linear Complementary Pairs and LCD Codes}
\author{Ting Zheng\thanks{Ting Zheng is with the Hubei Key Laboratory of Applied Mathematics, Faculty of Mathematics and Statistics, Hubei University, Wuhan 430062, China (e-mail: zhengtingtxy@163.com).}}
\begin{document}
\maketitle
\begin{abstract}
For a binary linear complementary pair, how much can the best security parameter exceed the minimum distance of every LCD code with the same length and dimension? We determine both optima for $k\ge4$ and all lengths from $s(2^k-1)-\lfloor3k/2\rfloor$ to $s(2^k-1)+k-1$, where $s\ge1$. Every positive integer occurs as the exact gap for infinitely many lengths. The proof bounds the Gram rank by comparing the minimum and average weights of a coset. Explicit column operations attain the bound with prescribed hull dimension. A trace construction attains the unrestricted linear optimum at length $2^k-2^r$ with exact quasi-cyclic index $2^r$. For each fixed index in this family the gap grows as $k/4+O(1)$. Two families obtained by shortening Hamming and extended Hamming codes have rates tending to one and gap one.
\end{abstract}

\section{Introduction}
Let $C$ be a binary $[n,k]$ code and let $D$ be a binary $[n,n-k]$ code. The pair $(C,D)$ is a linear complementary pair (LCP) if $C\oplus D=\F_2^n$. Its security parameter is
\[
  \min\{d(C),d(D^\perp)\}
\]
where $d(C)$ is the minimum Hamming distance of $C$. The code $C$ is linear complementary dual (LCD) if $C\cap C^\perp=\{0\}$. In this case $(C,C^\perp)$ has security parameter $d(C)$. Massey~\cite{Massey} studied LCD codes, and Carlet et al.~\cite{Carlet} developed the LCP framework.

For fixed $n$ and $k$, denote the largest security parameter by $\lcp(n,k)$ and the largest minimum distances of binary LCD and unrestricted binary linear codes by $\lcd(n,k)$ and $\lin(n,k)$, respectively. Since $C$ and $D^\perp$ both have dimension $k$, we have
\[
  \lcd(n,k)\le \lcp(n,k)\le\lin(n,k)
\]
We study the difference
\begin{equation}\label{gap}
  \Delta(n,k)=\lcp(n,k)-\lcd(n,k)
\end{equation}
A single example can give a lower bound on $\lcp(n,k)$. To certify a strict advantage, we also need an upper bound valid for every LCD code. An exact comparison requires constructions meeting both upper bounds. The distinction already matters at length $1022$ and dimension $10$. A pair of security parameter $511$ is optimal among all linear pairs, but the decisive step in establishing a gap of three is to rule out an LCD code of distance $509$.

\subsection{Related work}
Choi et al.~\cite{Choi} determined the best security parameters of binary LCPs up to length $18$ and obtained optimal pairs for $n\equiv0,1\pmod{2^k-1}$. Their comparisons include advantages of one and two over LCD codes. These examples suggest asking whether the difference in~\eqref{gap} can be arbitrarily large and, more precisely, which integers it can attain.

G\"uneri~\cite{Guneri} used Solomon--Stiffler codes to obtain optimal pairs at Griesmer lengths. Li, Shi and Ling~\cite{Li} gave an existence criterion in terms of the all-one vector and the hull. In particular, a coordinate permutation suffices when the hull excludes that vector. Wu and Hyun~\cite{Wu} showed how adjoining simplex blocks to Griesmer codes yields further optimal pairs. These results supply tools for the LCP side of the comparison. An independent bound on the LCD distance is needed at the same parameters.

On the LCD side, Araya, Harada and Saito~\cite{Araya} studied the structure and classification of optimal LCD codes. Liu and Li~\cite{Liu} obtained detailed distance results in dimension six. Prescribing the dimension of the hull gives a common setting for several related problems. Kim~\cite{KimHull} developed a building-up construction for different hull dimensions. Li, Shi and Kim~\cite{OneHull} studied the largest distance for a one-dimensional hull. Li and Shi~\cite{Mass} classified optimal binary codes with various hull dimensions through length $13$. The present problem asks for a distance formula in which both the dimension and the length can grow.

Two further settings motivate the constructions below. Abdukhalikov et al.~\cite{QC} gave polynomial criteria and optimal examples for index-two quasi-cyclic and quasi-twisted pairs. For large dimensions, Araya et al.~\cite{Large} used Hamming parity-check matrices to study the transition between distances two and three. Ishizuka and Kamio~\cite{Caps} related distance at least four to caps and obtained nonexistence results for LCD codes. We use these two settings to examine the effect of a prescribed shift and of a high rate on the gap.

\subsection{Main result and contributions}
The repeated simplex code is a useful starting point. Its nonzero words have weight $s2^{k-1}$, yet its Gram matrix is zero for $k\ge3$. At this length an LCP can retain the full distance. An LCD code needs a nonsingular Gram matrix. We quantify the least weight loss needed to attain full rank, including the effect of adding or deleting columns.

Write $w_2(t)$ for the number of ones in the binary expansion of a nonnegative integer $t$. For integers $\ell$ and $j$, define
\begin{align}
 \tau(\ell)&=\min\{t\in\mathbb Z_{\ge0}:2t-w_2(t)\ge\ell\}\label{tau}\\
 \rho(j)&=\begin{cases}
 0 & j\le0\\
 \lceil j/4\rceil+1 & j>0,\ j\equiv4\pmod8\\
 \lceil j/4\rceil & j>0,\ j\not\equiv4\pmod8
 \end{cases}\label{function}
\end{align}
The first function records the loss allowed by the Griesmer bound. The second measures the loss imposed by a nonsingular Gram matrix.
\begin{thm}\label{main}
Let $k\ge3$, $s\ge1$, $B=s2^{k-1}$ and $n=s(2^k-1)-\ell$. Suppose
\begin{equation}\label{window}
 1-k\le\ell\le \min\{\lfloor3k/2\rfloor,2^{k-1}-2\}
\end{equation}
Then
\begin{align}
 \lcp(n,k)=\lin(n,k)&=B-\tau(\ell) \label{pairval}\\
 \lcd(n,k)&=B-\rho(k+2\ell) \label{lcdval}\\
 \Delta(n,k)&=\rho(k+2\ell)-\tau(\ell) \label{gapval}
\end{align}
\end{thm}
For $k\ge4$, the upper endpoint in~\eqref{window} is $\lfloor3k/2\rfloor$. Thus the theorem covers $k+\lfloor3k/2\rfloor$ consecutive lengths for every $s$. Positive $\ell$ means that the length is reduced, and negative $\ell$ means that it is increased. The two simplest cases $\ell=0,1$ give the gaps $\rho(k)$ and $\rho(k+2)-1$.

The scope of the result can be seen in three ways.
\begin{enumerate}
\item \emph{Exact comparison.} The cases $\ell=0,-1$ recover the LCP values for the two residue classes studied in~\cite{Choi}. We give the matching LCD optima and treat all intermediate lengths in~\eqref{window}. For example, at $k=6$ we recover $\lcd(63s,6)=32s-2$ from~\cite{Liu}. For $k=8h$ the gap at $s(2^k-1)$ is $2h$, and for $k=8h+3$ it is $2h+1$. Hence every positive integer occurs infinitely often.
\item \emph{Prescribed hull.} Sections~\ref{ranksec} and~\ref{blocks} give an upper bound and a matching generator matrix for each admissible hull dimension in Theorem~\ref{hull}. The construction uses two recursion steps and a fixed list of initial cases. Section~\ref{linear} combines the LCP criterion with subspace deletions and gives the largest gap in the interval. No classification of all codes of a given length is required.
\item \emph{Structure and rate.} Section~\ref{qcsec} gives trace representations with exact index $2^r$ and compares them with unrestricted LCD codes. The absolute gap is unbounded for each fixed $r$, although $k/n$ tends to zero. Section~\ref{high} uses parity-check matrices to give two high-rate comparisons with gap one. These are applications of the large-dimension theory cited above. They leave open the question of an unbounded gap at rates bounded away from zero.
\end{enumerate}

\section{A rank bound for binary codes}\label{ranksec}
\subsection{Generator matrices and cosets}
All inner products, ranks and matrix products are over $\F_2$. Weights and column counts are ordinary integers. For a binary code $C$, write $\Hull(C)=C\cap C^\perp$. If $G$ and $G'$ generate $C$ and $D^\perp$, respectively, then for a column vector $x\in\F_2^k$,
\[
 x\T G\in D\ \Longleftrightarrow\ x\T G(G')\T=0
\]
The map $x\mapsto x\T G$ is injective, so $C\cap D=\{0\}$ precisely when $G(G')\T$ is nonsingular. In particular, taking $G'=G$ shows that
\begin{equation}\label{kernel}
 \dim\Hull(C)=k-\rk(GG\T)
\end{equation}
We will bound this rank by counting the weights of words in a coset. If $A$ has $b$ rows and $y$ is a binary row vector of the same length as each row, the words $y+x\T A$ form the coset $y+\operatorname{row}(A)$. Even if the rows are dependent, every word occurs equally often as $x$ varies. Write
\[
 \mu(A,y)=2^{-b}\sum_{x\in\F_2^b}\wt(y+x\T A),\qquad
 \delta(A,y)=\min_{x\in\F_2^b}\wt(y+x\T A)
\]
A symmetric binary matrix $M$ is alternating if $x\T Mx=0$ for all $x$. Since the off-diagonal terms occur in equal pairs, this is equivalent to all diagonal entries being zero.
\begin{lem}\label{coset}
For any binary matrix $A$ and any $y$ as above,
\begin{equation}\label{cosineq}
 \rk(AA\T)\le4\big(\mu(A,y)-\delta(A,y)\big)
\end{equation}
If equality holds, then $AA\T$ is alternating.
\end{lem}
\begin{IEEEproof}
We use induction on the number $b$ of rows. The case $b=0$ is immediate. Let $a_i$ be the $i$th column. For $v\in\F_2^b$ and $\epsilon\in\F_2$, put
\[
 m_\epsilon(v)=|\{i:a_i=v,\ y_i=\epsilon\}|
\]
Each column $v$ contributes $vv\T$ to the Gram matrix. Hence
\[
 AA\T=\sum_{v\ne0}\big(m_0(v)+m_1(v)\big)vv\T
\]
If $m_0(v)=m_1(v)$ for all $v\ne0$, every coefficient in this sum is even and $AA\T=0$. Otherwise fix any nonzero $v$ with unequal counts.

\emph{Counting on two hyperplanes.} Split the messages into the two sets $H_\eta=\{x:x\T v=\eta\}$, $\eta\in\F_2$. Each has size $2^{b-1}$. The columns equal to $v$ contribute $m_1(v)$ to the weight on $H_0$ and $m_0(v)$ on $H_1$. Zero columns contribute the same fixed amount to both. For a column $w\notin\{0,v\}$, the two vectors $v,w$ are independent over $\F_2$. Thus for either prescribed value of $x\T w$ the system
\[
 x\T v=\eta,\qquad x\T w=\gamma
\]
has $2^{b-2}$ solutions. The coordinate belonging to $w$ is therefore one on exactly half of either hyperplane, independently of $y_i$. If $\mu_\eta$ denotes the average on $H_\eta$, then
\[
 \mu_0-\mu_1=m_1(v)-m_0(v),\qquad
 \frac{\mu_0+\mu_1}{2}=\mu(A,y)
\]
Choose $\eta$ giving the smaller average. Since the counts differ by a nonzero integer,
\begin{equation}\label{half}
 \mu_\eta=\mu(A,y)-\frac{|m_1(v)-m_0(v)|}{2}\le\mu(A,y)-\frac12
\end{equation}

\emph{Restriction of the generator matrix.} Choose $x_0\in H_\eta$ and a matrix $R$ whose rows form a basis of $v^\perp$. Each $x\in H_\eta$ has a unique expression $x=x_0+R\T z$ with $z\in\F_2^{b-1}$. Put $A'=RA$ and $y'=y+x_0\T A$. Then
\[
 y+x\T A=y'+z\T A',\qquad
 \mu(A',y')=\mu_\eta,\qquad \delta(A',y')\ge\delta(A,y)
\]
Adjoin one row to $R$ to obtain an invertible matrix $P$. The matrix $A'(A')\T$ is a principal submatrix of $PAA\T P\T$ obtained by deleting one row and one column. Each deletion decreases rank by at most one. By induction and~\eqref{half},
\begin{align}
 \rk(AA\T)&\le 2+\rk(A'(A')\T)\nonumber\\
 &\le 2+4\big(\mu_\eta-\delta(A',y')\big)\nonumber\\
 &\le 2+4\big(\mu(A,y)-1/2-\delta(A,y)\big)\nonumber\\
 &=4\big(\mu(A,y)-\delta(A,y)\big)\label{restriction}
\end{align}

\emph{Equality.} Suppose equality holds and the rank is positive. The mean is an integer or a half-integer because each nonzero column contributes $1/2$ and each zero column contributes $0$ or $1$. Hence the rank is even and at least two. Each inequality in~\eqref{restriction} is an equality. The induction hypothesis implies that $RAA\T R\T$ is alternating, so $x\T AA\T x=0$ for every $x\in v^\perp$.

The choice of $v$ was arbitrary among the columns with unequal counts. There must be at least two distinct such nonzero vectors $v,w$, since otherwise the outer-product sum has rank at most one. The two hyperplanes $v^\perp$ and $w^\perp$ have sum $\F_2^b$. The map $x\mapsto x\T AA\T x$ is linear over $\F_2$ by symmetry, so it is zero on their sum. Rank zero already gives an alternating matrix.
\end{IEEEproof}

\subsection{Using a translated simplex block}

Let $S_k$ be the $k\times(2^k-1)$ matrix whose columns are the distinct nonzero vectors of $\F_2^k$. For $k\ge3$ and $x\ne0$,
\begin{equation}\label{simplex}
 S_kS_k\T=0,\qquad \wt(x\T S_k)=2^{k-1}
\end{equation}
For $x\ne0$, the kernel of $v\mapsto x\T v$ has $2^{k-1}$ elements. The other coset contains all $2^{k-1}$ vectors evaluated to one. The $i$th diagonal entry of $S_kS_k\T$ counts vectors with $v_i=1$, and the $(i,j)$ entry for $i\ne j$ counts those with $v_i=v_j=1$. These counts are $2^{k-1}$ and $2^{k-2}$, both even. This proves~\eqref{simplex}.

\begin{prop}\label{rank}
Let $G$ generate a binary $[n,k,d]$ code $C$ with $k\ge3$. Let $m_0$ denote the number of zero columns in $G$, and let $s$ be a positive integer with $d\le s2^{k-1}$. Then
\begin{equation}\label{general}
 k-\dim\Hull(C)=\rk(GG\T)\le 2(n+s-2d-m_0)
\end{equation}
where $\Hull(C)=C\cap C^\perp$. Equality in the inequality implies that all codewords have even weight.
\end{prop}
\begin{IEEEproof}
The first equality follows from~\eqref{kernel}. In the sum of the weights of all codewords, a nonzero column contributes $2^{k-1}$ and a zero column contributes zero. Since the zero message contributes zero weight, this gives
\begin{equation}\label{avg}
 (2^k-1)d\le \sum_{x\ne0}\wt(x\T G)=(n-m_0)2^{k-1}
\end{equation}
The difficulty in applying Lemma~\ref{coset} directly to $G$ is that the zero codeword has weight zero. To ensure that the minimum weight of a coset records $d$, set $N=s(2^k-1)$, $B=s2^{k-1}$ and take
\[
 A=(G\mid\underbrace{S_k\mid\cdots\mid S_k}_{s}),\qquad
 y=(\mathbf0_n\mid\mathbf1_N)
\]
Adding $\mathbf1_N$ complements the last $N$ coordinates. For every $x\in\F_2^k$, equation~\eqref{simplex} gives
\[
 \wt(y+x\T A)=
 \begin{cases}
 N & x=0\\
 N-B+\wt(x\T G)&x\ne0
 \end{cases}
\]
The least weight among nonzero messages equals $N-B+d$, which is at most $N$ by hypothesis. All zero columns of $A$ are in $G$, where $y$ is zero. Thus
\[
 \delta(A,y)=N-B+d,\qquad \mu(A,y)=\frac{n-m_0+N}{2}
\]
The appended blocks do not change the Gram matrix, since $AA\T=GG\T+sS_kS_k\T=GG\T$. As $2B-N=s$, Lemma~\ref{coset} yields
\begin{align*}
 \rk(GG\T)&\le4\left(\frac{n-m_0+N}{2}-N+B-d\right)\\
 &=2(n+s-2d-m_0)
\end{align*}
If equality holds, $GG\T$ is alternating. For any $x$, the parity of $\wt(x\T G)$ is the inner product of $x\T G$ with itself, namely $x\T GG\T x=0$.
\end{IEEEproof}

\begin{cor}\label{upper}
Let $k\ge3$, $s\ge1$ and $n=s(2^k-1)-\ell\ge k$ with $\ell\ge0$. Then
\[
 \lcd(n,k)\le s2^{k-1}-\rho(k+2\ell)
\]
\end{cor}
\begin{IEEEproof}
For an LCD code, $d\le B$ follows from~\eqref{avg}. Put $t=B-d$. By~\eqref{general},
\[
 k\le4t-2\ell-2m_0\le4t-2\ell
\]
Thus $t\ge\lceil(k+2\ell)/4\rceil$. If $k+2\ell\equiv4\pmod8$ and $4t=k+2\ell$, then $t$ is odd and equality holds in~\eqref{general}. Hence $d$ is even, contrary to $d=B-t$ with $B$ even. This gives the additional unit in~\eqref{function}.
\end{IEEEproof}

\section{Optimal LCD codes and prescribed hulls}\label{blocks}
\subsection{Changes to a simplex matrix}
Start with $s$ copies of $S_k$ placed side by side. For each operation, take fresh standard basis vectors $u,v,w$ as needed. Delete one copy of each listed column and insert one copy of each column in the insertion list. If $\mathcal R$ and $\mathcal I$ denote the two lists, the decrease in weight for a message $x$ is
\[
 L(x)=\sum_{z\in\mathcal R}[x\T z]-\sum_{z\in\mathcal I}[x\T z]
\]
Here $[a]$ represents the integer $0$ or $1$ corresponding to $a\in\F_2$. Over $\F_2$, deletions and insertions both add $zz\T$ to the Gram matrix. Write
\[
 J=\begin{pmatrix}0&1\\1&0\end{pmatrix},\qquad
 K=\begin{pmatrix}0&0&1\\0&1&0\\1&0&0\end{pmatrix}
\]
\begin{table}[!ht]
\centering
\caption{Elementary operations on disjoint sets of basis vectors}
\label{ops}
\small
\renewcommand{\arraystretch}{1.16}
\begin{tabular}{cccccc}
\toprule
Operation & Deleted & Inserted & Length change & Gram block & $\max_x L(x)$\\
\midrule
$N$ & $u,v,u+v$ & $\varnothing$ & $-3$ & $J$ & 2\\
$P$ & $u+v$ & $u,v$ & $1$ & $J$ & 0\\
$R$ & $u,v$ & $u+v$ & $-1$ & $J$ & 2\\
$U$ & $u$ & $v$ & $0$ & $I_2$ & 1\\
$V$ & $u,v$ & $w,u+w$ & $0$ & $K$ & 1\\
$A$ & $\varnothing$ & $u$ & $1$ & $[1]$ & 0\\
$D$ & $u$ & $\varnothing$ & $-1$ & $[1]$ & 1\\
\bottomrule
\end{tabular}
\end{table}

For the three operations $N,P,R$, the same three columns change their multiplicities by one. Since subtraction and addition agree in $\F_2$, their contribution is
\[
 uu\T+vv\T+(u+v)(u+v)\T=uv\T+vu\T
\]
In the ordered coordinates $u,v$ this is $J$. Put $a=[x\T u]$, $b=[x\T v]$ and $c=[x\T w]$. For bits $a,b$ we have $[a+b\bmod2]=a+b-2ab$ as integers. The weight losses for the three operations are therefore
\begin{align*}
 L_N(x)&=a+b+(a+b-2ab)=2(a+b-ab)\\
 L_P(x)&=(a+b-2ab)-a-b=-2ab\\
 L_R(x)&=a+b-(a+b-2ab)=2ab
\end{align*}
Their maxima are $2,0,2$, attained at $(1,0),(1,0),(1,1)$, respectively. Operation $U$ adds $uu\T+vv\T$, giving $I_2$, and $L_U(x)=a-b\le1$. For $V$ we obtain
\begin{align*}
 uu\T+vv\T+ww\T+(u+w)(u+w)\T&=vv\T+uw\T+wu\T\\
 L_V(x)&=a+b-c-(a+c-2ac)\\
 &=b-2c(1-a)\le1
\end{align*}
The first line gives $K$ in the ordered coordinates $u,v,w$, and the last bound is attained at $(0,1,0)$. Operations $A,D$ both contribute $uu\T$, with losses $-a,a$, respectively. Each matrix block is a permutation matrix and is therefore nonsingular.

The two operations $N$ and $P$ explain the dependence on the residue modulo eight. They both create rank two. Four such blocks return the length to its initial value if one uses $N$ once and $P$ three times. This restores eight dimensions of Gram rank at a cost of at most two in distance.

\subsection{Assembly in each residue class}
For $n=s(2^k-1)-\eps$ with $\eps\in\{0,1\}$, a closed description is convenient. Juxtaposition of operation symbols means that the operations use disjoint sets of consecutive basis vectors. For instance, $NP^3$ uses eight basis vectors, has length change $-3+3=0$ and decreases each weight by at most two. Its Gram matrix is the direct sum of four copies of $J$. Put $H=NP^3$.

\begin{table}[!ht]
\centering
\caption{Constructions for $k=8h+j$. Each loss is measured from $B=s2^{k-1}$.}
\label{plans}
\small
\renewcommand{\arraystretch}{1.15}
\begin{tabular}{ccccc}
\toprule
 &\multicolumn{2}{c}{$\eps=0$}&\multicolumn{2}{c}{$\eps=1$}\\
\cmidrule(lr){2-3}\cmidrule(lr){4-5}
$j$ & Operations & Loss bound & Operations & Loss bound\\
\midrule
0 & $H^h$ & $2h$ & $H^{h-1}NP^2AD$ & $2h+1$\\
1 & $H^{h-1}NP^2AU$ & $2h+1$ & $H^hD$ & $2h+1$\\
2 & $H^hU$ & $2h+1$ & $H^hR$ & $2h+2$\\
3 & $H^hV$ & $2h+1$ & $H^hUD$ & $2h+2$\\
4 & $H^hU^2$ & $2h+2$ & $H^hVD$ & $2h+2$\\
5 & $H^hUV$ & $2h+2$ & $H^hNPA$ & $2h+2$\\
6 & $H^hV^2$ & $2h+2$ & $H^hNP^2$ & $2h+2$\\
7 & $H^hNP^2A$ & $2h+2$ & $H^hNPAU$ & $2h+3$\\
\bottomrule
\end{tabular}
\end{table}

Write $k=8h+j$ with $0\le j\le7$. An exponent zero denotes the empty sequence. Whenever $h-1$ occurs, $h\ge1$ since $k\ge3$. In each row of Table~\ref{plans}, the selected operations use all $k$ basis vectors exactly once. Their total length change is $-\eps$. Every deleted vector is nonzero, and no vector is deleted twice, so one simplex block suffices for the deletions.

Let $G$ be the resulting matrix. By~\eqref{simplex}, the starting Gram matrix is zero. The operations in Table~\ref{ops} act on disjoint coordinates of the message, so $GG\T$ is a direct sum of nonsingular blocks. Thus $G$ has rank $k$ and generates an LCD code. Adding the weight losses in each row of Table~\ref{plans} gives, for every nonzero $x$,
\[
 \wt(x\T G)\ge B-\rho(k+2\eps)
\]
Corollary~\ref{upper} with $\ell=\eps$ proves optimality for these two cases.

\subsection{A recursion covering consecutive lengths}
For an operation sequence using $p$ basis vectors, write $W(p,\ell)$ when the number of deletions minus the number of insertions is $\ell$. We require every block to be nonsingular and the weight loss to be at most $\rho(p+2\ell)$. We first construct such sequences in the interval
\[
 I_p=\{-\lfloor p/2\rfloor,\ldots,\lfloor3p/2\rfloor\}
\]
\begin{lem}\label{rec}
For every $p\ge2$ and every $\ell\in I_p$, there exists a sequence $W(p,\ell)$ satisfying these requirements. No column is deleted twice.
\end{lem}
\begin{IEEEproof}
For $p=2,3$ the initial values are listed below. The entries follow by adding the losses of Table~\ref{ops} on disjoint sets of basis vectors.
\[
\begin{array}{c|rrrrrr}
 \ell&-1&0&1&2&3&4\\ \hline
 W(2,\ell)&P&U&R&DD&N&\text{--}\\
 \rho(2+2\ell)&0&1&2&2&2&\text{--}\\ \hline
 W(3,\ell)&AU&V&UD&AN&DDD&ND\\
 \rho(3+2\ell)&1&1&2&2&3&3
\end{array}
\]
Suppose $p\ge4$. Prepending $P$ uses two new basis vectors and increases the length by one without decreasing the minimum distance. Prepending $N$ uses two new basis vectors and reduces the length by three with loss at most two. Thus we may use
\begin{equation}\label{recur}
 W(p,\ell)=
 \begin{cases}
 P\,W(p-2,\ell+1) & \ell+1\in I_{p-2}\\
 N\,W(p-2,\ell-3) & \text{otherwise}
 \end{cases}
\end{equation}
We check that the second branch is always defined when the first fails. Let $a=-\lfloor p/2\rfloor$ and $b=\lfloor3p/2\rfloor$. Then $I_{p-2}=[a+1,b-3]\cap\mathbb Z$, and hence
\begin{align*}
 \ell+1\in I_{p-2}&\ \Longleftrightarrow\ a\le\ell\le b-4\\
 \ell-3\in I_{p-2}&\ \Longleftrightarrow\ a+4\le\ell\le b
\end{align*}
For $p\ge4$, $b-a\ge7$. Hence $b-4\ge a+3$, leaving no missing integer between the two ranges. The net deficits in the two branches are $-1+(\ell+1)=\ell$ and $3+(\ell-3)=\ell$. The loss in the first branch is bounded by
\[
 0+\rho\big((p-2)+2(\ell+1)\big)=\rho(p+2\ell)
\]
In the second branch, $\ell-3\in I_{p-2}$ gives $p+2\ell-8\ge0$. From~\eqref{function}, $\rho(j+8)=\rho(j)+2$ for $j\ge0$. Hence the bound is
\[
 2+\rho\big((p-2)+2(\ell-3)\big)=2+\rho(p+2\ell-8)=\rho(p+2\ell)
\]
In either branch the Gram block is the direct sum of $J$ and the smaller nonsingular block. A deleted column has nonempty support inside its own set of coordinates, so no deletion can be repeated in another block. This completes the induction.
\end{IEEEproof}

\subsection{Optimal distance with a prescribed hull dimension}
Let $d_h(n,k)$ denote the largest minimum distance among binary $[n,k]$ codes with hull dimension exactly $h$. In particular $d_0(n,k)=\lcd(n,k)$.
\begin{thm}\label{hull}
Let $k\ge3$, $s\ge1$, $2\le p\le k$ and $n=s(2^k-1)-\ell$. If $1-p\le\ell\le\min\{\lfloor3p/2\rfloor,2^{k-1}-2\}$, then
\begin{equation}\label{hullvalue}
 d_{k-p}(n,k)=s2^{k-1}-\rho(p+2\ell)
\end{equation}
\end{thm}
\begin{IEEEproof}
Write $B=s2^{k-1}$. The binary Griesmer bound~\cite{Griesmer} states that a binary $[n,k,d]$ code satisfies
\[
 n\ge g_k(d)=\sum_{i=0}^{k-1}\left\lceil d/2^i\right\rceil
\]
Since $2^i$ divides $B$ for $0\le i\le k-1$, each summand at $B+1$ exceeds the corresponding summand at $B$ by one. Therefore
\[
 g_k(B+1)=\sum_{i=0}^{k-1}(s2^{k-1-i}+1)=s(2^k-1)+k>n
\]
The last step follows from $\ell\ge1-p\ge1-k$. Thus $d\le B$ also for negative $\ell$. Put $t=B-d$. For hull dimension $k-p$, Proposition~\ref{rank} gives
\[
 p\le2(n+s-2d-m_0)=4t-2\ell-2m_0\le4t-2\ell
\]
If $p+2\ell\le0$, the required bound follows from $t\ge0$. Otherwise $t\ge\lceil(p+2\ell)/4\rceil$. When $p+2\ell\equiv4\pmod8$, equality with $(p+2\ell)/4$ forces $m_0=0$ and equality in~\eqref{general}. The code would be even, whereas $d=B-t$ would be odd. This proves $d\le B-\rho(p+2\ell)$ in all cases.

For attainment, begin with $s$ copies of $S_k$. If $\ell\in I_p$, use $W(p,\ell)$ on $e_1,\ldots,e_p$. The operations change only the leading $p$ rows and columns of the Gram matrix. If $\ell\notin I_p$, the assumed upper bound on $\ell$ forces $\ell<-\lfloor p/2\rfloor$. Set $a=-\ell$. Since $\lfloor p/2\rfloor<a\le p-1$, both exponents in the following sequence are nonnegative
\[
  P^{p-a}A^{2a-p}
\]
This sequence uses $2(p-a)+2a-p=p$ basis vectors and adds $(p-a)+(2a-p)=a$ columns in total. Since both $P$ and $A$ have nonpositive weight loss, it gives the required bound $\rho(p-2a)=0$.

In both cases let $G$ be the resulting matrix. For some nonsingular $p\times p$ matrix $M$ and every $x\ne0$ we have
\[
 GG\T=\begin{pmatrix}M&0\\0&0_{k-p}\end{pmatrix},\qquad
 \wt(x\T G)\ge B-\rho(p+2\ell)
\]
It is important to verify the row rank when $p<k$. Equation~\eqref{function} gives $\rho(p+2\ell)\le\rho(4p)\le p+1$. For $k\ge4$, $p+1\le k+1<2^{k-1}\le B$. For $k=3$, $p+2\ell\le7$ and $\rho(7)=2<B$. Thus $x\T G\ne0$ for every nonzero $x$. The matrix has row rank $k$, so~\eqref{kernel} gives hull dimension $k-p$. The upper and lower bounds agree.
\end{IEEEproof}

Taking $p=k$ proves~\eqref{lcdval}. For example, with $s=1$, $k=10$ and $\ell=3$, the same length $1020$ yields $d_0=508$, $d_4=508$ and $d_8=510$. The intermediate case has $p+2\ell=12$, so the extra unit in~\eqref{function} is necessary even for a nontrivial hull.

\section{Optimal pairs and their exact advantage}\label{linear}

\subsection{Obtaining a pair by coordinate transpositions}
To make the construction reproducible, we give a matrix form of the permutation criterion of Li, Shi and Ling~\cite{Li}. The argument specifies a transposition at every step.
\begin{lem}\label{permutation}
Let $C$ be a binary $[n,k,d]$ code with generator matrix $G$ and $\mathbf1\notin\Hull(C)$. One can obtain a matrix $G'$ from $G$ by $\dim\Hull(C)$ successive column transpositions such that $G(G')\T$ is nonsingular. The pair $(C,\operatorname{row}(G')^\perp)$ then has security parameter $d$.
\end{lem}
\begin{IEEEproof}
Start with $G'=G$. If $M=G(G')\T$ is singular, take nonzero $u,v$ with $u\T M=0$ and $Mv=0$. The words $a=u\T G$ and $b=v\T G'$ are nonzero. Neither is all ones. Indeed, if $a=\mathbf1$, then $\mathbf1\in C$ and every word of $\operatorname{row}(G')$ has even weight. Permutation equivalence makes $C$ even as well, contradicting the hull condition. Interchanging the roles proves the assertion for $b$.

Let $I_0=\{i:a_i=0\}$ and $I_1=\{i:a_i=1\}$. Both are nonempty. If $b_i=b_j$ for every $i\in I_0$ and $j\in I_1$, fixing one index in each set shows that $b$ is constant on the whole coordinate set. Thus we can choose $i,j$ such that $a_i+a_j=b_i+b_j=1$.

Let $g_i,g'_i$ denote the $i$th columns of $G,G'$. Before the transposition the terms of $M$ in positions $i,j$ are $g_i(g'_i)\T+g_j(g'_j)\T$. After interchanging the two columns of $G'$ they are $g_i(g'_j)\T+g_j(g'_i)\T$. Put $z=g_i+g_j$ and $z'=g'_i+g'_j$. Adding the two expressions in characteristic two gives
\[
 M'=M+z(z')\T,\qquad u\T z=1,\qquad (z')\T v=1
\]
If $M'x=0$, multiplication by $u\T$ gives $(z')\T x=0$ and hence $Mx=0$. Conversely, these two conditions imply $M'x=0$. Since $v\in\ker M$ and $(z')\T v=1$, the functional $x\mapsto (z')\T x$ maps $\ker M$ onto $\F_2$. Consequently
\[
 \ker M'=\ker M\cap(z')^\perp,\qquad
 \dim\ker M'=\dim\ker M-1
\]
The initial nullity is $\dim\Hull(C)$ by~\eqref{kernel}. Every step preserves permutation equivalence, so the argument applies until the nullity is zero. The two row spaces have the same weight distribution, and the nonsingular product gives the required direct sum.
\end{IEEEproof}

\subsection{The Griesmer bound and a deletion construction}
We now determine the other optimum in Theorem~\ref{main}. The binary expansion specifies the subspaces to be deleted from a simplex matrix. This is the Solomon--Stiffler construction used for optimal pairs by G\"uneri~\cite{Guneri}, with columns restored when the given length exceeds the Griesmer length.

\begin{IEEEproof}[Completion of the proof of Theorem~\ref{main}]
First let $\ell\le0$. The Griesmer bound used in Theorem~\ref{hull} gives $d\le B$. Append $-\ell$ copies of a fixed nonzero column to $s$ copies of $S_k$. A nonzero message orthogonal to that column still has weight $B$. The all-one word cannot occur, since the restriction to the simplex blocks would be all ones. Lemma~\ref{permutation} now yields $\lcp(n,k)=B$.

Suppose $\ell>0$. For $0\le u<2^{k-1}$, divisibility of $B$ by $2^{k-1}$ gives
\begin{align}
 g_k(B-u)&=s(2^k-1)-\sum_{i=0}^{k-1}\lfloor u/2^i\rfloor\nonumber\\
 &=s(2^k-1)-2u+w_2(u)\label{gs}
\end{align}
To see the last equality, let $u=\sum_{j\in J_u}2^j$. For fixed $i$, division by $2^i$ followed by taking the integer part discards precisely the bits below position $i$. Reversing the order of summation gives
\[
 \sum_{i=0}^{k-1}\left\lfloor\frac{u}{2^i}\right\rfloor
 =\sum_{j\in J_u}\sum_{i=0}^j2^{j-i}
 =\sum_{j\in J_u}(2^{j+1}-1)=2u-w_2(u)
\]
Take $t=\tau(\ell)$. To justify applying~\eqref{gs} at $t$ and $t-1$, write $k=2a+\eta$ with $\eta\in\{0,1\}$. Then $w_2(k)=w_2(a)+\eta\le a+\eta=\lceil k/2\rceil$. Thus
\[
 2k-w_2(k)\ge 2k-\lceil k/2\rceil=\lfloor3k/2\rfloor\ge\ell
\]
It follows that $1\le t\le k<2^{k-1}$ for $k\ge3$. By definition, $2(t-1)-w_2(t-1)<\ell\le2t-w_2(t)$. Substituting these two inequalities into~\eqref{gs} gives
\[
 g_k(B-t)\le n<g_k(B-t+1)
\]
Consequently $\lin(n,k)\le B-t$.

Write $t=\sum_{j\in J}2^j$. For each $j\in J$, choose a coordinate subspace $U_j$ of dimension $j+1$ using disjoint basis vectors. This is possible because
\[
 \sum_{j\in J}(j+1)\le\sum_{j\in J}2^j=t\le k
\]
The spaces $U_j$ form a direct sum, so the sets $U_j\setminus\{0\}$ are disjoint. Delete their union from one copy of $S_k$. The number of columns deleted is
\[
 \sum_{j\in J}(2^{j+1}-1)=2t-w_2(t)\ge\ell
\]
For fixed $x\ne0$ the lost positions in $U_j$ are exactly the solutions of $x\T v=1$ in $U_j$. If $x\in U_j^\perp$ there is no solution. Otherwise the restriction of $v\mapsto x\T v$ to $U_j$ is surjective with a kernel of dimension $j$. Every solution belongs to one coset of that kernel, so
\[
 \big|\{v\in U_j:x\T v=1\}\big|=
 \begin{cases}
 0 & x\in U_j^\perp\\
 2^j & x\notin U_j^\perp
 \end{cases}
\]
The loss for any message is at most $\sum_{j\in J}2^j=t$. Restore any $2t-w_2(t)-\ell$ deleted columns. Restoration cannot decrease a weight, and the length is now $n$. Since $B-t>0$, the resulting generator has rank $k$. The Griesmer inequality already proved rules out distance $B-t+1$, so the distance after restoration is exactly $B-t$.

All codeword weights are at most $B$. By~\eqref{window}, $n-B=s(2^{k-1}-1)-\ell>0$. Hence the all-one vector is absent from the code. Applying the same LCP criterion proves~\eqref{pairval}. Subtraction of~\eqref{lcdval} gives~\eqref{gapval}.
\end{IEEEproof}

\subsection{Explicit families and the largest gap in the interval}
Put $N=s(2^k-1)$. The next table specializes Theorem~\ref{main}. Each row is subject to~\eqref{window}. For the last two rows use the binary expansions of $2^{a-1}$ and $2^{a-1}+2^{b-1}$ in~\eqref{gs}.
\begin{table}[!ht]\centering
\caption{Specializations of the exact formulas. In the last two rows $a\ge1$ and, when present, $1\le b<a$.}
\label{special}\small\renewcommand{\arraystretch}{1.2}
\begin{tabular}{ccc}
\toprule
$n$ & $\lcp(n,k)$ & $\lcd(n,k)$\\\midrule
$N+c,\ 1\le c<k$ & $B$ & $B-\rho(k-2c)$\\
$N-2$ & $B-2$ & $B-\rho(k+4)$\\
$N-3$ & $B-2$ & $B-\rho(k+6)$\\
$N-4$ & $B-3$ & $B-\rho(k+8)$\\
$N-5$ & $B-4$ & $B-\rho(k+10)$\\
$N-(2^a-1)$ & $B-2^{a-1}$ & $B-\rho(k+2^{a+1}-2)$\\
$N-(2^a+2^b-2)$ & $B-2^{a-1}-2^{b-1}$ & $B-\rho(k+2^{a+1}+2^{b+1}-4)$\\
\bottomrule
\end{tabular}
\end{table}
\begin{cor}\label{peak}
Over the entire interval~\eqref{window}, the largest gap is $\rho(k)$. For $0\le c<k$, the gap at $N+c$ is zero exactly when $c\ge\lceil k/2\rceil$.
\end{cor}
\begin{IEEEproof}
For $\ell\le0$, both statements follow from monotonicity of $\rho$ and $\tau(\ell)=0$. For $\ell>0$, we have $w_2(\tau(\ell))\ge1$, whence $\tau(\ell)\ge\lfloor\ell/2\rfloor+1$. For positive integers $j$, the eight residue classes in~\eqref{function} give
\[
 \rho(j+2)-\rho(j)\le1,\qquad
 \rho(j+4)-\rho(j)\le2,\qquad
 \rho(j+6)-\rho(j)\le2
\]
Writing $\ell=4u+v$ with $0\le v\le3$ and using $\rho(j+8)=\rho(j)+2$ yields $\rho(k+2\ell)-\rho(k)\le\lfloor\ell/2\rfloor+1$. Apply~\eqref{gapval} and take $\ell=0$ for attainment.
\end{IEEEproof}

\begin{cor}\label{every}
Every positive integer occurs as $\Delta(n,k)$ for infinitely many lengths.
\end{cor}
\begin{IEEEproof}
Set $\ell=0$ and vary $s$. For $h\ge1$ take $k=8h$ to obtain $2h$. For $h\ge0$ take $k=8h+3$ to obtain $2h+1$.
\end{IEEEproof}

\section{Optimal quasi-cyclic pairs of prescribed index}\label{qcsec}
Let $T$ be the cyclic right shift by one coordinate. The index of a quasi-cyclic code is the smallest positive integer $q$ for which $T^qC=C$. An LCP has exact index $q$ here if each of its two codes has index $q$ in the given coordinate order. We next impose this condition while retaining the unrestricted optimum.

\subsection{Absolute traces and the inverse map}
For $L=\F_{2^m}$, write $\Tr_L(x)=\sum_{i=0}^{m-1}x^{2^i}$. Squaring and using $x^{2^m}=x$ gives $\Tr_L(x)^2=\Tr_L(x)$, so the trace is binary. It is $\F_2$-linear. Its defining polynomial is nonzero of degree $2^{m-1}<2^m$, hence it cannot be zero at every field element. For any $b\in L^*$ multiplication by $b$ permutes $L$, and therefore
\begin{equation}\label{balanced}
 |\{x\in L:\Tr_L(bx)=0\}|=|\{x\in L:\Tr_L(bx)=1\}|=2^{m-1}
\end{equation}
In particular, the pairing $(b,x)\mapsto\Tr_L(bx)$ is nondegenerate. The following identity explains why inversion in the second code turns a coordinate inner product into a trace pairing.
\begin{lem}\label{trace}
Let $L=\F_{2^m}$ and let $\Tr_L$ denote its absolute trace. For all $a,b\in L$,
\[
 \sum_{x\in L^*}\Tr_L(ax)\Tr_L(b/x)=\Tr_L(ab)
\]
\end{lem}
\begin{IEEEproof}
Expanding the two traces yields
\[
 \sum_{i,j=0}^{m-1}a^{2^i}b^{2^j}
 \sum_{x\in L^*}x^{2^i-2^j}
\]
Let $\beta$ generate $L^*$ and put $e=2^i-2^j$. If $i=j$, the inner sum is $2^m-1=1$ in $L$. If $i\ne j$, then $0<|e|<2^m-1$, whence $\beta^e\ne1$ and
\[
 \sum_{x\in L^*}x^e=\sum_{t=0}^{2^m-2}(\beta^e)^t
 =\frac{(\beta^e)^{2^m-1}-1}{\beta^e-1}=0
\]
Only $i=j$ contributes. Summing these terms gives $\sum_{i=0}^{m-1}(ab)^{2^i}=\Tr_L(ab)$.
\end{IEEEproof}

\subsection{A trace realization at repeated simplex lengths}
We first give a direct realization of the known LCP value in~\eqref{pairval} for $\ell=0$. It illustrates the role of inversion in the quasi-cyclic construction below. Let $L=\F_{2^k}$ and choose $\lambda_1,\ldots,\lambda_s\in L^*$ with $\lambda=\sum_{i=1}^s\lambda_i\ne0$. For odd $s$ take all $\lambda_i=1$. For even $s$ take the first $s-1$ entries equal to one and the last entry different from zero and one. Index the coordinates by $1\le i\le s$ and $x\in L^*$. For $a,b\in L$, put
\[
 p(a)_{i,x}=\Tr_L(ax),\qquad z(b)_{i,x}=\Tr_L(b\lambda_i/x)
\]
Both images have dimension $k$ and every nonzero word has weight $s2^{k-1}$, since $x\mapsto\lambda_i/x$ permutes $L^*$. By Lemma~\ref{trace},
\[
 \langle p(a),z(b)\rangle=\sum_{i=1}^s\Tr_L(ab\lambda_i)=\Tr_L(ab\lambda)
\]
The pairing is nondegenerate. Thus the first image and the dual of the second image form an LCP with security parameter $s2^{k-1}$.

\subsection{A trace construction of prescribed index}

\begin{thm}\label{qc}
Let $1\le r\le k-2$ and $n=2^k-2^r$. There is a binary $[n,k]$ LCP of exact index $2^r$ with security parameter
\[
 \lcp(n,k)=\lin(n,k)=2^{k-1}-2^{r-1}
\]
Its advantage over the largest minimum distance of any binary $[n,k]$ LCD code satisfies
\begin{equation}\label{qcineq}
 \Delta(n,k)\ge\left\lceil\frac{k-2}{4}\right\rceil
\end{equation}
For $r=1$ the exact value is $\Delta(2^k-2,k)=\rho(k+2)-1$.
\end{thm}
\begin{IEEEproof}
\emph{Construction.} Put $q=2^r$, $m=k-r$, $F=\F_q$ and $L=\F_{2^m}$. Fix a primitive element $\alpha$ of $L$. Order the coordinates in blocks indexed by $x=1,\alpha,\ldots,\alpha^{2^m-2}$. Within each block use the same ordering of $a\in F$ with zero first. Define
\[
 \pi(a)=\begin{cases}0 & a=0\\ a^{-1}& a\ne0\end{cases}
 \qquad
 \lambda_a=\begin{cases}\alpha & a=0\\ 1 & a\ne0\end{cases}
\]
For $u\in F$ and $v\in L$ let
\begin{align}
 c(u,v)_{x,a}&=\Tr_F(ua)+\Tr_L(vx) \label{c}\\
 e(u,v)_{x,a}&=\Tr_F(u\pi(a))+\Tr_L(v\lambda_a/x) \label{e}
\end{align}
Let $C$ and $E$ be the images of these two linear maps, respectively, and set $D=E^\perp$.

\emph{Weights and dimensions.} The correspondence $(x,a)\mapsto(\lambda_a/x,\pi(a))$ is a permutation. Indeed, the second component determines $a$ uniquely, after which the first determines $x$. It suffices to compute the weights in $C$. There are $2^m-1$ blocks of size $2^r$. For $u\ne0$ and a fixed $x$, the equation
\[
 \Tr_F(ua)=1+\Tr_L(vx)
\]
It has $2^{r-1}$ solutions in $a$ by~\eqref{balanced}, so $\wt(c(u,v))=(2^m-1)2^{r-1}=n/2$. If $u=0$ and $v\ne0$, every block is constant. Exactly $2^{m-1}$ values of $x\in L^*$ satisfy $\Tr_L(vx)=1$, since removing $x=0$ removes no solution. This gives weight $2^r2^{m-1}=2^{k-1}$.

Only $(0,0)$ maps to the zero word. Both maps are binary linear and injective, so their images have dimension $r+m=k$. There are $(2^r-1)2^m$ choices with $u\ne0$ and $2^m-1$ with $u=0,v\ne0$. The common weight enumerator of $C$ and $E$ is
\begin{equation}\label{weights}
 1+(2^r-1)2^m z^{n/2}+(2^m-1)z^{2^{k-1}}
\end{equation}

\emph{Complementarity.} All sums in this part are evaluated in $\F_2$. For any $b\in L$, the sum $\sum_{x\in L^*}\Tr_L(bx)$ equals zero. For $b=0$ this is immediate. For $b\ne0$ the number of ones is $2^{m-1}$, which is even since $m\ge2$. Inversion permutes $L^*$, so the same holds with $x$ replaced by $1/x$. Expand the inner product in~\eqref{c} and~\eqref{e}. Its two mixed terms are
\begin{align*}
 \sum_{a\in F}\Tr_F(ua)\sum_{x\in L^*}\Tr_L(v'\lambda_a/x)&=0\\
 \sum_{a\in F}\Tr_F(u'\pi(a))\sum_{x\in L^*}\Tr_L(vx)&=0
\end{align*}
The term involving only traces over $F$ is repeated $2^m-1$ times. Its summand at $a=0$ is zero. Applying Lemma~\ref{trace} over $F$ gives
\[
 (2^m-1)\sum_{a\in F^*}\Tr_F(ua)\Tr_F(u'/a)=\Tr_F(uu')
\]
For the remaining term, apply the same lemma over $L$ at each $a$. Since $\sum_{a\in F}\lambda_a=\alpha+(2^r-1)=\alpha+1$, we obtain
\begin{align*}
 \langle c(u,v),e(u',v')\rangle
 &=\Tr_F(uu')+\sum_{a\in F}\Tr_L(vv'\lambda_a)\\
 &=\Tr_F(uu')+\Tr_L((\alpha+1)vv')
\end{align*}
Suppose $c(u,v)\in C\cap E^\perp$. Taking $v'=0$ gives $\Tr_F(uu')=0$ for every $u'\in F$, whence $u=0$. Taking $u'=0$ gives $\Tr_L((\alpha+1)vv')=0$ for every $v'\in L$. Nondegeneracy and $\alpha\ne1$ imply $v=0$. Thus $C\cap D=\{0\}$. Since $\dim D=n-\dim E=n-k$, this proves $C\oplus D=\F_2^n$. Equation~\eqref{weights} gives $d(C)=d(D^\perp)=n/2$.

\emph{Exact index.} At coordinate $(x,a)$, the right shift by $q$ positions reads the old coordinate $(\alpha^{-1}x,a)$. Substitution gives
\[
 T^q c(u,v)=c(u,\alpha^{-1}v),\qquad T^q e(u,v)=e(u,\alpha v)
\]
Thus $q$ is a shift preserving each code. To prove minimality, number the coordinates from zero and collect the boundaries at which at least one maximum-weight word changes value. For a code $X$ let
\[
 \mathcal B(X)=\{i\in\mathbb Z/n\mathbb Z:
  \exists\,y\in X,\ \wt(y)=\max_{z\in X}\wt(z),\ y_i\ne y_{i+1}\}
\]
Any shift preserving $X$ preserves $\mathcal B(X)$. In both codes the maximum-weight words are exactly those with $u=0$ and $v\ne0$. In $C$ such words are constant within each block. Adjacent blocks have distinct field labels, so some trace functional distinguishes them. Consequently $\mathcal B(C)$ is the residue class $q-1$ modulo $q$.

For $E$, the field elements evaluated by the trace functional in block $x$ are
\[
  \alpha/x,\ \underbrace{1/x,\ldots,1/x}_{q-1}
\]
The first two labels differ, since $(\alpha+1)/x\ne0$. By~\eqref{balanced} one can choose $v$ with $\Tr_L(v(\alpha+1)/x)=1$. For this word the first two symbols are distinct. All remaining labels in the block agree, and the first label of the next block is $\alpha/(\alpha x)=1/x$, including across the last block. Thus
\[
 \mathcal B(C)=\{i:i\equiv q-1\pmod q\},\qquad
 \mathcal B(E)=\{i:i\equiv0\pmod q\}
\]
If $T^j X=X$, the shift permutes the maximum-weight words, so $\mathcal B(X)+j=\mathcal B(X)$ in $\mathbb Z/n\mathbb Z$. Either displayed residue class forces $q\mid j$. Finally, a permutation preserves inner products, so $T^j(E^\perp)=(T^jE)^\perp$. Taking duals in both directions shows that $D$ and $E$ have the same preserving shifts. Both $C$ and $D$ have exact index $q$.

\emph{Optimality and gap.} By~\eqref{avg} and $0<n<2^k-1$,
\[
 \lin(n,k)\le\left\lfloor\frac n2+\frac{n}{2(2^k-1)}\right\rfloor=\frac n2
\]
For an optimal LCD code, Proposition~\ref{rank} with $s=1$ yields
\[
 k\le 2(n+1-2\lcd(n,k))=2+4\Delta(n,k)
\]
This proves~\eqref{qcineq}. For $r=1$ apply Theorem~\ref{main} with $s=\ell=1$.
\end{IEEEproof}

\subsection{Exact gaps and a one-unit interval for larger indices}
Theorem~\ref{qc} supplies an optimal pair. We now compare that pair with all LCD codes of the same length and dimension, without imposing any shift condition on the LCD codes.
\begin{thm}\label{qcsharp}
Let $2\le r\le k-2$, $n=2^k-2^r$ and $\ell=2^r-1$. Then
\begin{equation}\label{sandwich}
  \rho(k-2)\le\Delta(n,k)\le\rho(k)
\end{equation}
The lower endpoint is attained if at least one of the following conditions holds
\[
 2^r-1\le\lfloor3k/2\rfloor
 \quad\lor\quad k\bmod8\in\{0,3,6,7\}
\]
In every other case the two endpoints differ by one.
\end{thm}
\begin{IEEEproof}
By Theorem~\ref{qc} and Corollary~\ref{upper},
\[
 \Delta(n,k)\ge\rho(k-2+2^{r+1})-2^{r-1}=\rho(k-2)
\]
Here $8$ divides $2^{r+1}$. When $\ell\le\lfloor3k/2\rfloor$, Theorem~\ref{main} proves equality. This includes every admissible $r=2$.

For $r\ge3$, we construct an LCD code by deleting a subspace and then applying the length-preserving operations of Lemma~\ref{rec}. It is essential that no operation request a previously deleted column. Put $m=k-r\ge2$. For the standard bases $e_1,\dots,e_k$ and $f_1,\dots,f_m$, define a linear surjection $Q$ by
\[
 Q(e_i)=f_{1+((i-1)\bmod m)}
\]
The first $m$ basis vectors map onto a basis, so $U=\ker Q$ has dimension $k-m=r$. Let $R$ be the $k\times r$ matrix whose columns are any basis of $U$. The nonzero elements of $U$ appear exactly once as columns of $RS_r$. Their deletion removes $2^r-1$ positions and leaves length $n$. Since $r\ge3$,
\[
 (RS_r)(RS_r)\T=R(S_rS_r\T)R\T=0
\]
For any nonzero message $x$ the deleted part has weight zero when $R\T x=0$ and weight $2^{r-1}$ otherwise. The Gram matrix of the remaining columns is therefore zero and their minimum distance is at least $2^{k-1}-2^{r-1}$.

Use $W(k,0)$ on consecutive basis vectors. Each column it deletes is $e_i$ or $e_i+e_{i+1}$. Both have nonzero image under $Q$, as consecutive basis vectors have distinct images. Every required column is therefore available. The resulting Gram matrix is nonsingular and the additional loss is at most $\rho(k)$. This proves the upper bound in~\eqref{sandwich}. Finally, direct substitution in~\eqref{function} gives
\[
\begin{array}{c|cccccccc}
 k\bmod8&0&1&2&3&4&5&6&7\\\hline
 \rho(k)-\rho(k-2)&0&1&1&0&1&1&0&0
\end{array}
\]
This completes the proof.
\end{IEEEproof}

For index four the exact gap is $\rho(k-2)$ for every $k\ge4$. For index eight it is $\rho(k-2)$ for every $k\ge5$. For index sixteen this conclusion holds for all $k\ge10$ and also for $k=6,7,8$. For instance, at $(n,k)=(48,6)$ the two optima are $24$ and $22$, even though the deletion of $15$ columns falls outside~\eqref{window}.

\section{Two families with rates tending to one}\label{high}
The preceding families have rates tending to zero as $k$ grows. We next show how a strict gap can persist when the rate tends to one. The relevant LCD bounds belong to the large-dimension setting of Araya et al.~\cite{Large} and the cap bounds of Ishizuka and Kamio~\cite{Caps}. We include elementary proofs for the specific intervals used here to make the two comparisons explicit.

If $H$ is a full row rank parity-check matrix of $C$, then $C$ is LCD exactly when $HH\T$ is nonsingular, since $H$ generates $C^\perp$. The distance is at least three if and only if the columns are distinct and nonzero. Distance at least four further requires that no two columns sum to a third.

\subsection{Shortenings of Hamming codes}
\begin{thm}\label{hamming}
Let $m\ge5$, $0\le t\le m-1$, $n=2^m-1-t$ and $k=n-m$. Then
\[
 \lcp(n,k)=\lin(n,k)=3,\qquad \lcd(n,k)=2
\]
\end{thm}
\begin{IEEEproof}
Begin with the $m\times(2^m-1)$ parity-check matrix $S_m$ of the binary Hamming code. Deleting $t$ columns from a parity-check matrix corresponds to shortening the code on these coordinates, since the removed symbols have been set to zero in every parity equation. Let $H$ be the remaining matrix. A proper subspace of $\F_2^m$ contains at most $2^{m-1}-1$ nonzero vectors, whereas $n\ge2^m-m>2^{m-1}$ for $m\ge5$. Hence $\rk H=m$. Its columns are distinct and nonzero, so $\ker H$ has dimension $n-m$ and distance at least three.

Every nonzero linear combination of the rows of $H$ is a punctured simplex word of weight at most $2^{m-1}<n$. Thus $\mathbf1\notin\operatorname{row}(H)=(\ker H)^\perp$. In particular, $\mathbf1\notin\Hull(\ker H)$, and Lemma~\ref{permutation} gives an LCP of security parameter at least three.

Conversely, for any check set $S$ giving distance at least four, fix $x\in S$. If $z\in S\cap(S+x)$, then $z=y+x$ with $y\in S$. The vectors $x,y,z$ are nonzero and distinct, contradicting three-column independence. Thus $2n=|S|+|S+x|\le2^m$, contrary to $n>2^{m-1}$. This proves the linear and LCP optima.

For any code of distance at least three, its $m$-row check matrix consists of distinct nonzero columns. Completing it with the $t$ missing columns $Z$ recovers $S_m$ up to a permutation. Therefore
\[
 HH\T+ZZ\T=S_mS_m\T=0,\qquad
 \rk(HH\T)=\rk(ZZ\T)\le t<m
\]
The dual is not LCD, so the original code cannot be LCD either.

To attain two, start with $I_m$. If $n-m$ is odd, append $z=e_1+e_2$ once. Fill the remaining positions by equal pairs of $e_1$. The Gram matrix is $I_m$ or $I_m+zz\T$, both nonsingular since $z\T z=0$. No column is zero, so the distance is at least two.
\end{IEEEproof}

\subsection{Shortenings of extended Hamming codes}
We give the short density argument needed to identify the possible parity-check sets.
\begin{lem}\label{dense}
Let $V=\F_2^p$ and let $S\subset V$ satisfy $S\cap(S+S)=\varnothing$. If $|S|>2|V|/5$, then $S$ is contained in an affine hyperplane not containing zero.
\end{lem}
\begin{IEEEproof}
Put $W=S+S$. For $h=a+b\in W$ with $a,b\in S$, both translates $S+a$ and $S+b$ lie in $V\setminus S$. Hence
\[
 |S\cap(S+h)|=|(S+a)\cap(S+b)|\ge3|S|-|V|>|S|/2
\]
For $h,h'\in W$, the two subsets $S\cap(S+h)$ and $S\cap(S+h')$ of $S$ meet in some $x$. Thus $h+h'=(x+h)+(x+h')\in W$. Consequently $W$ is a proper subspace of size at least $|S|>|V|/4$, so it is a hyperplane. Since $S$ is disjoint from $W$, it lies in the other coset.
\end{IEEEproof}

\begin{thm}\label{extended}
Let $m\ge5$, $0\le t\le m$, $n=2^m-t$ and $k=n-m-1$. Then
\[
 \lin(n,k)=4,\qquad \lcd(n,k)=3,\qquad
 \lcp(n,k)=\begin{cases}3&t=0\\4&1\le t\le m\end{cases}
\]
\end{thm}
\begin{IEEEproof}
Put $p=m+1$. The inequality $2^m>5m$ holds at $m=5$ and is preserved on replacing $m$ by $m+1$. Hence $n\ge2^m-m>2\cdot2^p/5$. A check set $S$ for distance at least four satisfies $S\cap(S+S)=\varnothing$. Lemma~\ref{dense} places $S$ in a coset of size $2^m$. A change of row basis sends its defining functional to the first coordinate. This transformation preserves the rank of the Gram matrix by congruence.

The full coset now has columns $(1,x\T)\T$ with $x\in\F_2^m$. The sum of their outer products is
\[
 \sum_{x\in\F_2^m}
 \begin{pmatrix}1\\x\end{pmatrix}
 \begin{pmatrix}1&x\T\end{pmatrix}
 =\begin{pmatrix}
 2^m&\sum_x x\T\\
 \sum_x x&S_mS_m\T
 \end{pmatrix}=0
\]
Each coordinate of $\sum_x x$ is zero since $2^{m-1}$ is even. As before, the $t$ omitted columns give a Gram rank at most $t\le m<p$. Thus an LCD code has distance at most three.

Let $A$ be the set of odd-weight vectors of $\F_2^p$. Remove $e_1,\ldots,e_t$ from $A$. The remaining columns have rank $p$, since any linear hyperplane other than the even-weight subspace meets $A$ in $2^{m-1}$ points. No two odd-weight columns sum to a third. The resulting code has distance at least four. Distance five would require $1+n+\binom n2\le2^{m+1}$ by disjoint radius-two balls, which fails since $n>2^{m-1}$ and $m\ge5$. If $t>0$, the column sum is $e_1+\cdots+e_t\ne0$, so the all-one word is absent from the code. The LCP criterion again gives four.

When $t=0$, the cardinality forces $S$ to be the entire affine hyperplane. Its column sum is zero, so $H\mathbf1\T=0$. Its defining functional also gives a vector $u$ with $u\T H=\mathbf1$. Thus for every code $X$ with these parameters and distance four,
\[
 \mathbf1\in X\cap X^\perp
\]
If both $C$ and $D^\perp$ had distance four, applying this fact first to $C$ and then to $D^\perp$ would give $\mathbf1\in C$ and $\mathbf1\in(D^\perp)^\perp=D$. This contradicts $C\cap D=\{0\}$ and gives $\lcp(n,k)\le3$.

It remains to attain three by an LCD code for every $t$. Choose $\eta\in\{0,1\}$ so that $p+t+\eta$ is even, and put $a=(p+t+\eta)/2$. From $A$ remove $e_1,\ldots,e_a$ and insert $e_1+e_j$ for $a<j\le p$. If $\eta=1$ also insert $e_1+e_2$. The columns are nonzero and distinct since $a\ge3$. Their number is $2^m-a+p-a+\eta=n$. Put
\[
 M=(e_1,\ldots,e_a,e_1+e_{a+1},\ldots,e_1+e_p),\qquad z=e_1+e_2
\]
Adding the first column of $M$ to each of its last $p-a$ columns gives $I_p$, so $M$ is nonsingular. Its first two columns are $e_1,e_2$ and hence $Mz=z$. The full odd-weight set contributes zero to the Gram matrix. The first $a$ columns of $M$ represent deletions and the last $p-a$ represent insertions. Thus
\[
 HH\T=MM\T+\eta zz\T=M(I_p+\eta zz\T)M\T
\]
Since $z\T z=0$ and the characteristic is two, $(I_p+\eta zz\T)^2=I_p$. Thus $HH\T$ has rank $p$, and $H$ checks a binary LCD code of dimension $n-p$. Its distinct nonzero columns ensure distance at least three, which meets the upper bound. Taking this LCD code with its dual also gives $\lcp(n,k)\ge3$ when $t=0$.
\end{IEEEproof}

For example, at $m=5$ the two dimensions $26$ and $25$ at length $31$ give the pairs of optima $(3,2)$ and $(4,3)$, respectively. At length $32$ and dimension $26$ the two optima are both three, even though the unrestricted linear optimum is four. Thus one shortening of the extended Hamming code changes the LCP optimum while leaving the LCD optimum unchanged.

\section{Examples and consequences}

\subsection{An index-two pair of length six}
Take $k=3$, $r=1$ and $\alpha^2+\alpha+1=0$ in $\F_4$. Use the message basis $(1,0),(0,1),(0,\alpha)$ in~\eqref{c} and~\eqref{e}. The generator matrices of $C$ and $E=D^\perp$ are
\[
 G_C=\begin{pmatrix}
 0&1&0&1&0&1\\
 0&0&1&1&1&1\\
 1&1&1&1&0&0
 \end{pmatrix},\qquad
 G_E=\begin{pmatrix}
 0&1&0&1&0&1\\
 1&0&0&1&1&1\\
 1&1&1&0&0&1
 \end{pmatrix}
\]
Direct multiplication yields $G_CG_E\T=I_3$, so $C\cap E^\perp=\{0\}$. Both codes have weight enumerator $1+4z^3+3z^4$. Hence the pair has security parameter three, whereas $\lcd(6,3)=2$.

\subsection{The parity correction at length 1022}

For $k=10$ and $n=1022$, the unrestricted optimum is $511$. The rank inequality alone gives $10\le4(512-d)-2$, allowing $d=509$. This value would force equality and hence an even code, which is impossible. The sequence $HR$ in Table~\ref{plans} gives an LCD code with minimum distance $508$. To construct it, delete the following columns from $S_{10}$.
\[
 e_1,\ e_2,\ e_1+e_2,\ e_3+e_4,\ e_5+e_6,\ e_7+e_8,\ e_9,\ e_{10}
\]
Insert the seven columns
\[
 e_3,\ e_4,\ e_5,\ e_6,\ e_7,\ e_8,\ e_9+e_{10}
\]
The resulting Gram matrix is the direct sum of five copies of $J$. The message $e_1+e_9+e_{10}$ loses four units of weight. In comparison, Theorem~\ref{qc} with $r=1$ gives an index-two LCP for which $C$ and $D^\perp$ both have weight enumerator $1+512z^{511}+511z^{512}$. The exact gap is three.

\begin{table}[!ht]
\centering
\caption{Exact optima for $s=1$. The right half admits quasi-cyclic pairs of index two.}
\label{data}
\small
\renewcommand{\arraystretch}{1.12}
\begin{tabular}{crrrrrrrr}
\toprule
 &\multicolumn{4}{c}{$n=2^k-1$}&\multicolumn{4}{c}{$n=2^k-2$}\\
\cmidrule(lr){2-5}\cmidrule(lr){6-9}
$k$ & $n$ & $\lcp$ & $\lcd$ & $\Delta$ & $n$ & $\lcp$ & $\lcd$ & $\Delta$\\
\midrule
3&7&4&3&1&6&3&2&1\\
4&15&8&6&2&14&7&6&1\\
6&63&32&30&2&62&31&30&1\\
8&255&128&126&2&254&127&125&2\\
9&511&256&253&3&510&255&253&2\\
10&1023&512&509&3&1022&511&508&3\\
12&4095&2048&2044&4&4094&2047&2044&3\\
16&65535&32768&32764&4&65534&32767&32763&4\\
\bottomrule
\end{tabular}
\end{table}
The entry $\lcd(63,6)=30$ in Table~\ref{data} agrees with the dimension-six result of Liu and Li~\cite{Liu}. 

\subsection{Following the gap through an interval}
Fix $k=10$ and $s=1$. Theorem~\ref{main} covers $1008\le n\le1032$. For $n=1013$, the deficit is $10$. Since $2\cdot5-w_2(5)=8$ and $2\cdot6-w_2(6)=10$, we have $\tau(10)=6$. The two spaces for the LCP construction have dimensions three and two, accounting for seven and three deleted columns. On the LCD side, $N^3PD^2$ uses ten basis vectors with deficit $9-1+2=10$ and loss at most eight. Thus the two optima are $506$ and $504$.
\begin{table}[!ht]\centering
\caption{Selected lengths in the interval for dimension ten}
\label{intervaltable}\small\renewcommand{\arraystretch}{1.14}
\begin{tabular}{rrrrrrr}
\toprule
$n$ & $\ell$ & $\tau(\ell)$ & $\rho(10+2\ell)$ & $\lcp$ & $\lcd$ & $\Delta$\\\midrule
1008&15&8&10&504&502&2\\
1013&10&6&8&506&504&2\\
1016&7&4&6&508&506&2\\
1018&5&4&6&508&506&2\\
1019&4&3&5&509&507&2\\
1020&3&2&4&510&508&2\\
1021&2&2&4&510&508&2\\
1022&1&1&4&511&508&3\\
1023&0&0&3&512&509&3\\
1024&-1&0&2&512&510&2\\
1026&-3&0&2&512&510&2\\
1027&-4&0&1&512&511&1\\
1028&-5&0&0&512&512&0\\
1032&-9&0&0&512&512&0\\
\bottomrule
\end{tabular}
\end{table}
Table~\ref{intervaltable} also shows the transition on the longer side. At $n=1027$ the gap is one. Increasing the length to $1028$ permits five $P$ blocks with no loss, and both optima reach $512$.

The accompanying Python program checks all 5,175 parameter pairs in~\eqref{window} for $3\le k\le64$ and $s=1$. It verifies the column counts, Gram ranks and the adjacent Griesmer bounds. For $k\le16$ it uses a Walsh transform to compute the weight loss over all nonzero messages for both constructions. It also checks the subspace deletion in Theorem~\ref{qcsharp} for $k\le13$ and the LCD check matrices of Theorem~\ref{extended} for $5\le m\le13$. The proofs above do not depend on these computations.

\section{Conclusion}
We determined both optima throughout a consecutive interval around each repeated simplex length. The largest gap in that interval is $\rho(k)$. The same rank argument gives exact distances for prescribed hull dimensions. At quasi-cyclic index $2^r$ with $r\ge2$, the gap at length $2^k-2^r$ equals $\rho(k-2)$ whenever $2^r-1\le\lfloor3k/2\rfloor$, and the remaining bounds differ by at most one. The high-rate families have gap one for the stated nonexceptional parameters. It remains to decide between the two possible values in Theorem~\ref{qcsharp} when they do not coincide and to determine whether an unbounded gap is possible at rates bounded away from zero.

\end{document}